\documentclass[a4,final]{oapaper}   
\usepackage{graphicx}
\usepackage{array}
\usepackage{tabularx}
\usepackage{epigraph}
\begin{document}

\title{The Epistemic Core of $\Lambda$CDM}
\righttitle{The Epistemic Core of $\Lambda$CDM}
\lefttitle{Antonio Ferreiro and Alex Fleuren}. 

\author{Antonio Ferreiro$^{1,\ast}$}
\author{Alex Fleuren$^{1}$}

\affil{$^{1}$Descartes Centre for the History and Philosophy of the Sciences and the Humanities, Utrecht University}
\affil{$^\ast$Corresponding author: Antonio Ferreiro; \email{a.e.ferreirodeaguiar@uu.nl}}

\begin{abstract}
On a standard picture, $\Lambda$CDM cosmology consists of General Relativity and Boltzmann theory supplemented by phenomenological models, such as dark matter, whose parameters are fixed by fitting the model to data. The picture is hypothetico-deductive, and it takes the meaning of theoretical terms to be supplied by theory alone, so that dark matter, which belongs to no theory of its own, is left a placeholder. We argue that this picture does not capture the epistemology of the program. Drawing on Curiel's account of Newtonian abduction and Norton's material theory of induction, we reconstruct two cases, the cosmological redshift and dark matter, in which data secure a theory model, and theory models deduced from it are then identified with data from which it was not inferred. We call this passage from data, through theory, to new data semantic production. Through it the data acquire physical content, and theoretical terms acquire a meaning that no theory alone fixes. The elements on which semantic production depends, and which cannot be replaced without losing it, form the epistemic core of $\Lambda$CDM. The dark matter fluid belongs to it; the microphysical identity of dark matter and baryogenesis do not. \end{abstract}

\maketitle

\section{Introduction}
\label{sec:intro}

\epigraph{ \emph{Long before we developed deep insight into the physics of
anisotropies, various groups had codes that determined the expected power spectra from
different models. Only much later did we come to understand why the anisotropies look
like they do.}}{\citet[p.~230]{Dodelson:2020bqr}}

Cosmology is an unusual branch of physics. Its modern history begins in 1917, when Einstein applied General Relativity to the universe on its largest scales and so introduced the very idea of a relativistic cosmological model, opening the way to the expanding Friedmann--Lema\^itre--Robertson--Walker (FLRW) models; yet for much of the century that followed, whether the universe on those scales could be the object of an empirical, physical science remained in question. Other branches of physics, from
thermodynamics and electromagnetism to quantum mechanics, also had to earn their status, but they did so within a few decades, and largely in the laboratory. Cosmology has no laboratory, and it earned its status through observations: the detection of the cosmic microwave background (CMB) in 1965, the measurement of its blackbody spectrum (1990) and of its anisotropies (1992), and the discovery of the accelerating expansion of the universe (1998). Over the same decades these increasingly precise data converged with a single cosmological model, \emph{the $\Lambda$CDM model}. \citet{Peebles:2022bya} dates ``this revolutionary convergence to a credible theory to the half decade from 1998 to 2003''. Since then, the model has undergone ``fine adjustments of parameters, not challenges to the basic framework of the theory''. What emerged is a mature research program, which we call \textit{$\Lambda$CDM cosmology}, whose many lines of inquiry share a stable methodological structure, which we will call its \textit{core}.\footnote{We borrow the term from the ``hard core'' of a research program in the sense of \citet{Lakatos:1970}. Unlike Lakatos's hard core, which is made irrefutable by a methodological decision, the core we describe is held together by the inferential relations among its components (§\ref{sec:core}).}

How is this structure usually described? On the textbook picture, well-established theories---General Relativity and Boltzmann theory---are supplemented with phenomenological models, elements these theories do not account for, such as dark matter; together they yield the $\Lambda$CDM model, whose free parameters are then fixed by data. This is how the model is standardly presented when its content and its parameters are stated \citep{LahavLiddle:2023,Ellis_Maartens_MacCallum_2012}. It is also the picture on which the dark sector is commonly judged: taken at face value, it makes dark matter an auxiliary hypothesis saved by a fit \citep{Merritt:2017}, or a label for our ignorance \citep[see the statements collected in][fn.~1]{Martens2022}.\footnote{The Particle Data Group review states the procedure: ``In conventional parameter estimation, a set of parameters is chosen by hand and the aim is to constrain their values'', and ``the minimum number of cosmological parameters varied in fits to data is six'' \citep[§25.1.3]{LahavLiddle:2023}. The ingredients so constrained are of unknown nature: of dark matter, \citet[ch.~1]{Ellis_Maartens_MacCallum_2012} write that ``uncertainty about its physical nature and detailed distribution is one of the major uncertainties of modern cosmology''. \citet{Merritt:2017} reads the picture as hypothetico-deductive and attacks it: dark matter and dark energy are ``auxiliary hypotheses that were invoked in response to observations that falsified the standard model''.} Schematically, the hypothetico-deductive schema (HDS) is
\begin{align}
   \text{Theories}\quad + \quad \text{Phenomenological models} \quad  &\implies & \quad  \text{$\Lambda$CDM Model} \nonumber \\ \text{$\Lambda$CDM Model}\quad +\quad \text{Data} \quad  &\implies & \{\Omega_{\mathrm{b}}h^2, \Omega_{\mathrm{c}}h^2, \Omega_{\Lambda}, \tau,
  A_{\mathrm{s}}, n_{\mathrm{s}}\}, \nonumber
    \label{eq:textbook} \tag{HDS}
\end{align}
where the parameters in brackets are the densities of baryons, of cold dark matter and of dark energy, the optical depth to reionization, and the amplitude and spectral index of the primordial perturbations. None is derived from an underlying theory, yet all are fixed with remarkable precision by fitting the model to the data.

The picture, albeit consistent, describes only the last step of the program, and it has two shortcomings. First, it is hypothetico-deductive: the phenomenological models enter as free hypotheses, credited by the success of the fit of the whole model, so that whatever is conjoined to a model that fits the data receives confirmation from the fit, without discrimination. Second, it is static, and silent about how empirical content \emph{is produced}. Indeed, in the standard picture, dark matter appears as a number, $\Omega_{\mathrm{c}}h^2$, whose only content is the gap it fills in the fit: a placeholder. \citet[§1]{Smeenk:Stein} puts the point vividly: treating the densities of dark matter and dark energy as free parameters ``amounts to taking out a mortgage against future physics''.

The first shortcoming has a precedent in the case closest to cosmology among the physical sciences: Newtonian celestial mechanics, where the systems studied cannot be manipulated either. Recent reconstructions of Newton's method have argued that a hypothetico-deductive picture cannot accommodate it. Newton's inference from Kepler's laws to the inverse-square law runs from structured data to theory: the data are premises of the inference, and the theory follows from them given the laws of motion and the propositions of Book~I \citep{Harper:2011}. \citet{Curiel_2020} calls this pattern of inference \textit{Newtonian abduction}, and formulates it relative to a framework rather than to a single theory, which allows it to be applied to $\Lambda$CDM cosmology, where theories, background theories, constitutive principles and phenomenological models are combined.

Once secured, the theory is turned back on the data, as one of the ``instruments in ongoing research'' that turn observations into measurements \citep[p.~278]{Smith:2014}. A theory secured from one set of data, applied to data from which it was not inferred, can also restructure them, identifying what were features of a curve or a spectrum with physical processes, and so giving the data a physical content they did not have before. Smith's account has already been brought to bear on cosmology by \citet{Smeenk:Stein}, who, following \citet{Stein:1994}, asks whether the parameters of $\Lambda$CDM have a clear physical status, rather than whether they fit the data. We propose a reconstruction of $\Lambda$CDM cosmology along these lines, and through it an answer to Smeenk's question. We show that the cosmological redshift (§\ref{subsec:expansion}) and dark matter (§\ref{subsec:peaks}) share this structure \footnote{The reconstruction is synchronic and concerns justification, not history. Historically, FLRW geometry was assumed decades before the Ehlers--Geren--Sachs theorem (1968) allowed it to be inferred from the isotropy of the CMB, and cold dark matter was introduced on the basis of galactic dynamics and structure formation \citep{Peebles:1982ff}. Likewise, in actual analyses all parameters are fitted jointly; our reconstruction locates where in the data the information that secures each inference comes from.}.

However, in the case of dark matter a further step is required. Given the framework, Newtonian abduction is deductive and therefore not ampliative: from the CMB it secures only a theory model in which the gravitating matter exceeds the baryonic matter, and no component of a new kind. Newton's argument also needed a second, inductive step, from a force towards each centre to one force acting between all bodies, which he licensed by his Rules of Reasoning. The Rules, however, extend what is known to bodies of kinds already known, and do not reach matter of a new kind. For this step we rely on \citet{Norton2024}'s material theory of induction, on which an inductive inference is warranted by facts of its domain, and is exactly as strong as those facts. In the case of dark matter, these facts are supplied by the theories of the framework itself, General Relativity, kinetic theory and atomic physics, and the component they secure is of a kind these theories can handle.

Newtonian celestial mechanics and $\Lambda$CDM cosmology differ, however, with respect to the second shortcoming. When Newton computes the mass of Jupiter, the laws of motion have already fixed what mass is. Dark matter belongs to no theory of its own: General Relativity and Boltzmann theory apply to it, but neither fixes what it is, so that a semantics read off a theory would leave it a placeholder awaiting one. Following \citet{curiel2020}, we ground empirical meaning in epistemology instead. The meaning of dark matter is given by General Relativity and Boltzmann theory, through the passage from the data from which it was inferred, by way of the theory models these theories deduce from it, to structured data from which it was not inferred. We call such passages from data, through theory, to new data \textit{semantic production}.

Semantic production also answers the epigraph: how cosmology went from fitting models to data to understanding why the data look as they do. Codes that computed power spectra from given parameters delivered prediction. Understanding came when the spectrum could be read as the imprint of sound waves in a photon--baryon fluid oscillating in gravitational potential wells, so that its features could be anticipated qualitatively, without running the codes \citep{HuSugiyama:1995,Hu:2001bc}.\footnote{Our account shares several themes with de Regt's contextual theory of scientific understanding \citep{deRegt:2017}: in particular, his treatment of phenomena as data models that are understood when embedded in models built on a theory, and his criterion that a theory is intelligible to scientists who can recognise its qualitatively characteristic consequences without exact calculation. A detailed comparison is left for future work.} Peebles, who contributed decisively to this understanding, was awarded the Nobel Prize in 2019 ``for theoretical discoveries in \textit{physical} cosmology''. The adjective names what semantic production achieves: theoretical structures that do not merely fit the data, but give them a physical content they did not have before.

The elements of the program on which semantic production depends, and which cannot be replaced without losing it, make up its \textit{epistemic core}, and they are what in $\Lambda$CDM cosmology has a clear physical status. Dark matter as gravitating, collisionless, cold matter belongs to it; its microphysical identity does not, and neither does baryogenesis. What remains outstanding on Smeenk's mortgage is only the embedding of dark matter in a theory beyond the framework.

This paper is organized as follows. Section~\ref{sec:components} distinguishes the components of $\Lambda$CDM cosmology. Section~\ref{sec:newtonian} introduces Newtonian abduction and semantic production, through Newton's measurement of the masses of the planets and the cosmological redshift. Section~\ref{sec:darkmatter} reconstructs the inference to dark matter, introducing material induction as the warrant for its second step, and the empirical meaning dark matter acquires. Section~\ref{sec:core} defines the epistemic core and shows why fundamental dark matter and baryogenesis lie outside it.
\section{The components of $\Lambda$CDM cosmology}
\label{sec:components}
We divide the components of the research program in two: material observations and a framework. The former is encoded in raw data that (e.g. photo-counting in a detector) are turned into \textit{structured data models} \citep{Curiel_2020}, with the help of further background theories that model the instruments, together with calibration and the correction of systematics \citep{Boyd2018-BOYEE-5}.

We take the \textit{framework} of $\Lambda$CDM cosmology to comprise several kinds of formal component. \textit{Theories}, General Relativity and Boltzmann (relativistic kinetic) theory, supply the dynamics \citep{Ellis_Maartens_MacCallum_2012}. \textit{Background theories} supply facts these dynamics require but do not derive, such as the atomic and nuclear physics of recombination and nucleosynthesis. 

Cosmology also requires \textit{constitutive principles}: structural premises the dynamics needs in order to produce cosmological models. They include the Copernican principle, the averaging procedure by which an inhomogeneous universe is coarse-grained onto a smooth background, and the positing of a congruence of fundamental observers \citep{Ellis_Maartens_MacCallum_2012}. Constitutive principles are not derivable from the theories, but they add structure to them: they restrict the solutions the theories allow to the subclass within which cosmological models can be formulated.\footnote{\citet[§2]{Smeenk:Stein} calls the Copernican principle constitutive of a conception of cosmology as physics, one that excludes explanations appealing to our location; \citet[§4.1]{Koberinski2022} treat it instead as a regulative principle in Peirce's sense, needed to get inquiry started and justified by its success rather than established a priori. Our use is closer to the first, but structural: a constitutive principle restricts the solutions the theories allow to those from which cosmological models can be built. On either reading, the principle is not shielded from test: it is open to consistency tests that do not presuppose it, such as the null test of \citet{Clarkson:2007pz}, whose quantity vanishes in every FLRW spacetime.} 

Finally, the framework includes \textit{phenomenological models}: dark matter, dark energy and the primordial power spectrum, of which we treat only dark matter here. Phenomenological models are usually characterised as ``remaining largely neutral with respect to the purported causal mechanisms or underlying fundamental theory'' \citep{Gelfert:2016}, and as models that, ``while failing to be derivable from a theory, incorporate principles and laws associated with theories'' \citep{FriggHartmannSEP}. The components of $\Lambda$CDM share this neutrality: there is no underlying theory of dark matter as such. But they are also close to what \citet{Redhead:1980} calls models that \textit{enrich} a theory that is ``incompletely specified'', leaving ``considerable latitude'' in its detailed structure, by ``filling in the missing detail''. Einstein's equations constrain the stress-energy tensor but are silent about its content; they admit a cosmological constant but do not fix its value; and, like Boltzmann theory, they do not fix the initial data on which they act. Dark matter, dark energy and the primordial spectrum fill in precisely these details.\footnote{The primordial power spectrum differs slightly, in that the equations of motion require initial data in order to have solutions at all; its role is closer to what \citet{Thebault2026} call semantic completion. This topic will be part of a future work.}

Whether these components are best classified as phenomenological in Gelfert's sense or as enriching in Redhead's is not important for our purposes; as Gelfert notes, it ``is a matter of degree''. What matters is that they are not deductively derivable from the theories of the framework, and that they enter it through the latitude those theories leave open, not through additional structure. This sets them apart from constitutive principles, which add structure, and from species (radiation, dust, neutrinos) supplied by background theories which fill the same gap but with content fixed by theories of their own. The label should not prejudge how they are introduced: whether they enter the programme as free hypotheses fitted to the data is the question of §\ref{sec:darkmatter}, for which §\ref{sec:newtonian} provides the tools.


\section{Newtonian abduction and semantic production}
\label{sec:newtonian}

We take the account of the inference that connects data to theory from \citet{Curiel_2020}, and introduce it through the Newtonian case on which it is built. To it we add an account of how this inference gives meaning to theoretical terms. The account is our own, although it agrees with Curiel's view that the semantics of a theory is grounded in its epistemology rather than in its ontology \citep{curiel2020}.

We distinguish three levels in the formalism: an abstract \textit{framework}, such as Newton's laws of motion; \textit{theory models}, the equations of motion of a kind of system together with their solutions; and \textit{structured data models}, observational results analysed so that they can be identified with theory models.\footnote{Curiel distinguishes generic equations of motion from the individual models obtained by fixing constants and initial conditions, and calls structured data models ``concrete models''. Nothing in what follows depends on these finer distinctions.} Turning raw observations into structured data models requires \textit{schematising the observer}: a model, within the theory, of the observer and the instrument \citep{Stein:1994,curiel2020}. Kepler's organisation of the planetary ephemerides into ellipses satisfying the Area and Harmonic Laws is Curiel's own example (pp.~32--33). 

\textit{Newtonian abduction} (NAS) is the demonstration that, given the framework, a structured data model is logically equivalent to a theory model \citep[§3]{Curiel_2020}:
\begin{align}
\text{framework} \implies \big[\,\text{structured data model} \iff \text{theory model}\,\big]. \label{eq:nabduction-schema}\nonumber \tag{NAS}
\end{align}
The framework stands outside the brackets, and it includes all the practices and principles that bring theory and data into contact, the schematised observer among them. Given the framework, the biconditional can be used in either direction. Used from left to right, with the structured data model as premise, it secures the theory model: this is Newtonian abduction proper. Used from right to left with the same pair, it merely returns the data from which the inference started: this is the hypothetico-deductive half of the equivalence. But it can also be used from right to left with new content: a theory model deduced from one already secured can be identified with structured data from which it was not inferred. This use connects two identifications, one that secures a theory model and one that identifies a model deduced from it with new data; the passage from the first data to the second we call \emph{semantic production}. We refer to the scheme, read in both directions, as the \textit{bidirectional scheme}.\footnote{When the structured data do not single out one theory model, the biconditional holds with a family of theory models, a weaker form of Newtonian abduction that Curiel also allows \citep[fn.~15]{Curiel_2020}. What is secured is then what the members of the family share.}

In Book III of the \textit{Principia} \citep{Newton:1726}, Newton first proves, within the framework of his laws of motion, that bodies orbiting a common centre and satisfying the Area and Harmonic Laws must be subject to a centripetal force varying as the inverse square of the distance (Book I, Prop.~2 and Cor.~6 to Prop.~4). He then notes that the Keplerian orbits satisfy these relations, and concludes that the planets are subject to an inverse-square force directed towards the Sun. The structured data model is a premise of the inference rather than a test of the deduction. The inference is deductive given the framework: the laws of motion and the propositions of Book I supply the other premises, and the theory model follows from them and the data. The conclusion therefore inherits whatever justification the framework has. What it secures is secured within the precision of the data, which successive refinements of the structured data model can improve \citep[fn.~20]{Curiel_2020}.

The abduction secures an inverse-square force towards the Sun and, from the Harmonic Law of their satellites, towards Jupiter and Saturn. It does not yet secure that these are one and the same force, that it acts between all bodies, or that it is proportional to their quantity of matter. Newton reaches these conclusions in the propositions that follow, beginning with the Moon test (Book III, Props.~4--7), and licenses them by his Rules of Reasoning. Curiel places the Rules within the framework, among its methodological principles: Rules II and IV, which Newton invokes in the argument for universal gravitation, tell us to ``prefer the single law for all planets, and indeed for all gravitating bodies'' \citep[§3]{Curiel_2020}. With the Rules in the framework, the step from a force towards each centre to universal gravitation does not differ in kind from the abduction: it is deductive given the framework, and the extension of the law to comets and to terrestrial bodies is, on Curiel's reading, further abduction.\footnote{Newton calls the propositions so obtained ``inferred by general induction from phenomena'' (Rule IV). Curiel holds that the term has no bearing on his reading, since Newton uses it for the pattern of reasoning Curiel calls Newtonian abduction \citep[fn.~24]{Curiel_2020}. \citet[p.~xiv]{Friedman:2022}, by contrast, reads Rule III as ``a principle of universal induction''. We return to the question in §\ref{subsec:rules}.} We follow Curiel in this section: the framework of Newton's celestial mechanics comprises the laws of motion, the propositions of Book I and the Rules of Reasoning, and what it secures from the phenomena is the law of universal gravitation. 

Once the law is secured, Newton uses it to compute and compare the masses of the Sun, Jupiter, Saturn and the Earth from the periods and distances of the bodies that orbit them (Book III, Prop.~8)---what \citet{Harper:2011} and \citet{Smith:2014} call \textit{theory-mediated measurement}. The observations are in part those from which the law was inferred, but they enter in a new way. In the abduction, what mattered about the satellites of Jupiter was that $a^3/T^2$ is the same for all of them: this is the Harmonic Law, and it fixes the exponent of the force. The value of the constant did no work. Once the law is secured, a theory model deduced from it identifies that value, compared with the corresponding constant for the planets, with the mass of Jupiter relative to that of the Sun.\footnote{Curiel gives theory-mediated measurement the form of a Newtonian abduction in which the theory takes the place of the framework and the values of the parameters that of the theory model \citep[fn.~15]{Curiel_2020}; read from left to right, the scheme yields the value. Our concern is the identification on which that reading rests, and what it does to the meaning of the law and of the data.} The structured data model is new, although the observations are not: it is a new structuring of the same observations (§\ref{subsec:net}). Since the laws of motion had already fixed what mass is, its meaning could be read off the theory, through what \citet{curiel2020} calls ``a pristine semantics based on ontology''; in Newton's case such a semantics and the epistemic one do not come apart. What the identification extends is the meaning of the law, which acquires content beyond the orbits from which it was inferred, and that of the data: before the law was secured, the period and distance of a satellite of Jupiter described a motion; after it, they measure the mass of Jupiter.\footnote{\label{fn:smith}The measurement depends on the generalised law, not on the abduction alone: reading the constant as a mass, rather than as the strength of an acceleration field, requires that the force be proportional to the mass of the attracting body (Book III, Prop.~7). \citet[p.~331 and fn.~108]{Smith:2014} notes that orbital data gave no confirmation of this before the twentieth century, since the masses entered the calculations only as $GM$; the decisive evidence came from Cavendish-type experiments.} This is semantic production. It answers Curiel's demand that ``an adequate semantics of a theory \ldots\ should reflect and accommodate its dynamic nature'' \citep[fn.~22]{Curiel_2020}. In what follows we show how it applies in cosmology, first through the cosmological redshift and then, extending the scheme to phenomenological models, through dark matter.

\subsection{Newtonian abduction and the FLRW universe}
\label{subsec:flrw}

From structured data of the CMB we can infer that the large-scale geometry of the universe is (almost) FLRW.\footnote{The reconstruction follows \citet[§2]{Smeenk:Stein}, who presents it as the most persuasive case for the FLRW models.} What we add is a reading of its logical form: it is a Newtonian abduction, and what it secures is the starting point for the identification of §\ref{subsec:expansion}.

The structured data model is built from raw photon counts across the sky, reduced through the instrument's beam and calibration and corrected for foregrounds, into a map that, once the dipole due to our peculiar motion is subtracted, is isotropic to high precision. Schematising the observer---modelling the detected photons, within General Relativity, as received along our world-line---allows this map to be identified with a theory model: the radiation is isotropic about our world-line. On its own this is compatible both with our occupying a preferred position in an inhomogeneous spacetime and with genuine homogeneity. Here a constitutive principle is needed. The Copernican principle---that we occupy no special place, in space and in time---converts isotropy for us into isotropy for all fundamental observers. This stronger theory model feeds a theorem internal to General Relativity, the Ehlers--Geren--Sachs (EGS) theorem \citep{Ellis_Maartens_MacCallum_2012}: in a region where the collision-less radiation is exactly isotropic about a geodesic, expanding fundamental congruence, the metric is FLRW.\footnote{The geodesic assumption holds if the fundamental observers comove with pressureless matter; it is part of the constitutive input and does not presuppose the dark sector of §\ref{sec:darkmatter}. For the actual, almost isotropic CMB, the almost-EGS theorem \citep{Stoeger:1994qs} also requires bounds on derivatives of the multipoles, which are not themselves observed \citep{Rasanen:2009} and are likewise constitutive input \citep[see also][§2]{Smeenk:Stein}.} Conversely, in an FLRW spacetime the radiation is isotropic for every fundamental observer. Given the framework, the equivalence holds in both directions:
\begin{align}
\left[\begin{gathered}\text{General Relativity,}\\ \text{Copernican principle}\end{gathered}\right]
\implies
\left[\ \left[\begin{gathered}\text{isotropic CMB map}\\ \text{(structured data model)}\end{gathered}\right]
\iff
\left[\begin{gathered}\text{FLRW spacetime}\\ \text{(theory model)}\end{gathered}\right]\ \right]. \nonumber
\end{align}
Read from left to right, this is Newtonian abduction: the EGS theorem plays the role of Book I, the isotropic map that of the Keplerian orbits. As in Newton's case, a principle of the framework does the generalising work. Newton's Rules take the law from the bodies observed to all bodies; the Copernican principle takes isotropy from our world-line to every fundamental observer. The difference lies in where the principle acts. The Rules extend the conclusion of the abduction; the Copernican principle supplies one of its premises, bridging the gap between what a single observer registers and what the theorem requires, a feature characteristic of cosmology.\footnote{Whether the Copernican principle could, like Newton's Rules in §\ref{subsec:rules}, be traded for facts of the domain is a question we leave open; on the regulative reading of \citet[§4.1]{Koberinski2022} (§\ref{sec:components}), it is justified by the success of the inquiry it makes possible. FLRW parameters are, moreover, defined relative to a procedure for averaging an inhomogeneous universe, and averaging does not commute with solving the field equations \citep[§§3--5]{Smeenk:Stein}. On our account the averaging procedure is constitutive input (§\ref{sec:components}): the meaning acquired by identification is fixed relative to it, and to the precision of the data.}

\subsection{Semantic production: redshift as a measure of cosmic expansion}
\label{subsec:expansion}

With FLRW secured, a theory-internal deduction gives the relation between the frequency of light at emission, measured by a fundamental observer with four-velocity $u^a_e$, and at observation, $u^a_o$ \citep{Wald:1984rg},
\begin{equation}
1+z\equiv \frac{\nu_e}{\nu_o}=\frac{\lambda_o}{\lambda_e}=\frac{a(\tau_o)}{a(\tau_e)} \quad \text{where} \quad \nu_i=-k_a u_i^a,\tag{cosmological redshift}
\label{eq:redshift}
\end{equation}
with $k^a$ the wave-vector of the light. This theory model can be identified with a structured data model from which FLRW was not inferred: the ratio between an observed spectral line and its laboratory wavelength. The identification changes what the structured data model is. Before FLRW was secured, the redshift of a spectral line was the measurement of a wavelength shift; after it, it is the measurement of how much the universe has expanded since the light was emitted.

This is the cosmological counterpart of the measurement of the mass of Jupiter. A structure secured by Newtonian abduction turns an existing kind of observation into a new kind of structured data model, and thereby extends its own meaning: it yields \emph{semantic production}. The scale factor $a(\tau)$, secured from the isotropy of the CMB, meant no more than that isotropy allowed; through its identification with redshift data it becomes a physical quantity that can be measured and that measures other things.

The process does not stop here. To turn a redshift into a distance or a cosmic time, one needs the expansion rate $H(z)$, which the Friedmann equation makes depend on the content of the universe. Once that content is secured (§\ref{sec:darkmatter}), the same redshift data acquire a further meaning. Semantic production is in this sense iterative. In the redshift example, however, everything that enters the scheme is part of the framework from the outset, as Newton's laws and Rules were. The question for the next section is whether a phenomenological model can enter the same scheme and acquire meaning through it.

\section{Dark matter as a phenomenological model}
\label{sec:darkmatter}

Dark matter, we argue, is not a free hypothesis confirmed by the fit of the model, but inferred. The inference has the two steps of Newton's argument: a Newtonian abduction, followed by a step from what the abduction secures to something more general. In Newton's case, on Curiel's reading, the second step was licensed by principles of the framework. Here no such principle is available, since the step is to matter of a new kind; we argue that it is a material induction.

\subsection{Newtonian abduction for dark matter}
\label{subsec:inequality}

The framework gives two, in principle independent, routes to the matter content of the universe. The Friedmann equation is sourced by all gravitating stress-energy. The photon--baryon fluid before recombination is coupled to matter through Thomson scattering, and so only to the baryons, whose density $\Omega_b h^2$ primordial nucleosynthesis (BBN) fixes independently \citep{Baumann:2022mni}. If the only matter were the baryonic matter we know, the matter that sources the Friedmann equation and the matter that scatters the photons would be the same, and $\Omega_m h^2 = \Omega_b h^2$.

The CMB tests this. Its angular power spectrum is a structured data model (Fig.~\ref{fig:cmb}), and the density of gravitating matter leaves several imprints on it, all of them gravitational. The clearest are its two angular scales: the spacing of the acoustic peaks, set by the sound horizon, and the onset of the damping tail, set by the diffusion of the photons. Both depend on the time available before recombination, and so on the expansion rate then, which the Friedmann equation makes depend on the homogeneous density of all gravitating stress-energy. In their ratio the distance to last scattering cancels, together with everything that fixes it after recombination \citep[§§7.4.4, 7.5.4]{Baumann:2022mni}. Given the framework and the content already known, the ratio fixes the density of gravitating matter, which comes out more than six times that of the baryons \citep{Planck:2018vyg}. The excess cannot be radiation, since the radiation density is already fixed by the temperature of the CMB and the neutrino content of the Standard Model.\footnote{This is a simplified picture of the inference, sufficient for our purposes. It leaves aside the other imprints of the matter density on the spectrum, such as the heights of the first peaks, which give the same value \citep[§7.5]{Baumann:2022mni}.} Within the contents the framework allows, the data require gravitating matter beyond the baryons:
\begin{align}
\left[\begin{gathered}\text{GR, Boltzmann theory,}\\ \text{recombination physics;}\\ \text{radiation, } \Omega_b h^2\ \text{(BBN)}\end{gathered}\right]
\implies
\left[\ \left[\begin{gathered}\text{CMB power spectrum}\\ \text{(structured data model)}\end{gathered}\right]
\iff
\left[\begin{gathered}\text{theory model with}\\ \Omega_m h^2 > \Omega_b h^2\end{gathered}\right]\ \right]. \nonumber
\end{align}
Read from left to right, this is again a Newtonian abduction, of the same form as the inference to FLRW: given the framework, the spectrum is equivalent, within the precision of the data, to the family of theory models whose density of gravitating matter it fixes, and in all of them the gravitating and the baryonic matter differ.\footnote{Textbooks draw the conclusion in a single step: ``comparing this to the measurement of the baryon density, we conclude that the universe must have non-baryonic dark matter'' \citep[p.~303]{Baumann:2022mni}. We separate its abductive part from its inductive part (§§\ref{subsec:rules}--\ref{subsec:induction}). } 

\subsection{From Newton's Rules to material induction}
\label{subsec:rules}

The inequality implies only a homogeneous source of the Einstein equations, which scales like baryonic matter but has no collision term with the baryons in the Boltzmann equations. It has not yet earned the label of \emph{dark matter}. Newtonian abduction tells us that something gravitates beyond the baryons; it does not tell us what it is. In Newton's case the corresponding step, from a force towards each centre to one force acting between all bodies, was licensed by the Rules of Reasoning, which §\ref{sec:newtonian} placed in the framework. No such rule licenses the step here. Rule II assigns the same causes to the same natural effects, and Rule III extends to all bodies the qualities ``found to belong to all bodies within the reach of our experiments'' \citep{Newton:1726}. Both extend what is known to bodies of kinds already known: the Moon is matter like terrestrial matter, and when the residuals in the orbit of Uranus led to Neptune, the inferred body was a planet like the others. A non-baryonic component is, by construction, matter of a kind beyond the reach of the experiments. Applied to it, the Rules either license nothing or, read as a general rule of inductive inference, license far too much: any unexplained gravitational effect could be referred to some unseen matter. Without a further warrant, the component would be a hypothesis, and we would be back with the hypothetico-deductive picture of §\ref{sec:intro}. What, then, warrants the step?

For an answer we turn to the material theory of induction of \citet{Norton2024}. Formal theories of induction hold that an inference is good because it instantiates a schema valid in every domain, as enumerative induction or inference to the best explanation are meant to be. Norton denies that there are such schemas. His account rests on three slogans: ``There are no universal rules of inductive inference''; ``All inductive inferences are warranted by facts''; ``All inductive inference is local'' \citep{Norton2024}.

Take Curie's inference from one sample of radium chloride to the crystal form of all radium chloride. What makes it good is not a schema that would also take her from one sample to the colour of all radium chloride. It is a fact of mineralogy: generally, each crystalline substance has a single characteristic crystallographic form \citep[pp.~24--28]{Norton2024}. Given this fact, the conclusion follows from the sample. The ``generally'' is what makes the inference inductive rather than deductive: the fact admits exceptions, so the conclusion may fail. And the fact is local: it warrants inferences about crystals and nothing else. An inductive inference is therefore exactly as strong as the fact that warrants it. The warranting facts are themselves empirical and supported in turn, so that inductive support forms a web of mutual relations rather than a tower resting on a rule. The facts that warrant the step to dark matter, as we now show, are supplied by the theories of the framework itself.\footnote{\label{fn:moon}Norton reads Newton's Moon test in the same way, replacing Rules I and II by a fact of the domain: ``terrestrial and lunar matter respond to the same forces'' \citep[pp.~258--62]{Norton2024}. That fact is not part of Newton's framework: it is a fact about matter, not a law of motion or a proposition of Book~I.}

\subsection{Material induction to dark matter}
\label{subsec:induction}

The step from the inequality to a component rests on four facts of the domain, supplied by the framework and its background theories:
\begin{itemize}
\item[(F1)] All stress-energy gravitates, whatever its kind: it is the source of the Friedmann equation (General Relativity).
\item[(F2)] Photons scatter only off charged matter, through Thomson scattering (atomic physics); and the baryons that take part in the photon--baryon fluid are already accounted for by BBN.
\item[(F3)] Matter is made of species that are either relativistic or non-relativistic, according to the ratio of their mass to the temperature; a non-relativistic species has negligible pressure unless it is coupled to a relativistic one, as the baryons are to the photons (kinetic theory).
\item[(F4)] The only non-baryonic matter species we know, the neutrinos, have masses bounded by laboratory measurements; at those masses they could make up only a small fraction of the required density, and they are not fully non-relativistic at recombination.
\end{itemize}
By (F1), the difference between the two densities is stress-energy of some kind. By (F2), it neither scatters photons nor belongs to the baryons fixed by BBN. By (F4), it is not made of the neutrinos we know. Since the radiation is already accounted for (§\ref{subsec:inequality}), it is, by (F3), non-relativistic; and, being coupled to no relativistic species---the only such coupling the domain knows being excluded by (F2)---it has negligible pressure. Hence
\begin{align}
\left[\begin{gathered}\Omega_m h^2 > \Omega_b h^2\\ \text{(theory model)}\end{gathered}\right]
\ \wedge\
\left[\begin{gathered}\text{facts of the domain}\\ \text{(F1)--(F4)}\end{gathered}\right]
\quad&\overset{\substack{\text{material}\\ \text{induction}}}{\Longrightarrow}\quad
\left[\begin{gathered}\text{non-baryonic, collisionless,}\\ \text{non-relativistic component}\\ \text{(theory model)}\end{gathered}\right], \nonumber
\end{align}
whose density, $\Omega_c h^2 = \Omega_m h^2 - \Omega_b h^2 > 0$, is the difference between all gravitating matter and the baryons.

The step is a material induction in Norton's sense. Its warrant is local: no general rule licenses positing an unseen component whenever an expansion rate exceeds expectation; what licenses this step are the facts (F1)--(F4), which also fix the space of live alternatives. A component that scatters photons but escapes BBN, or one coupled to an unknown relativistic species, is excluded because no fact of the domain warrants it. This sets the component apart from an arbitrary posit, such as a fluid with a free equation of state $w$, whose properties are parameters to be fitted and whose support comes only from the fit of the whole model, as in the textbook picture. The equation of state of the component is a conclusion: by (F3), $w \simeq 0$ follows from its being non-relativistic and coupled to no relativistic species. The inference is only as strong as its warrants, above all the extension of General Relativity to cosmological scales, and its warrant differs in kind from that of the abduction, which inherits the credentials of the framework: the existence of the component rests on the induction. It is weaker than Newton's generalisation, which extended a known force to bodies of known kinds. In one respect, however, it is better placed: its warranting facts are pieces of the theories of the framework, rather than facts about matter added to them (fn.~\ref{fn:moon}), so that the induction requires no change to the framework. What it secures is a component of a determinate kind, non-relativistic matter that interacts only through gravity, which those theories know how to handle; this is what allows the framework to deduce new theory models from it (§\ref{subsec:peaks}).

\begin{figure}[t]
\centering
\includegraphics[width=0.9\linewidth]{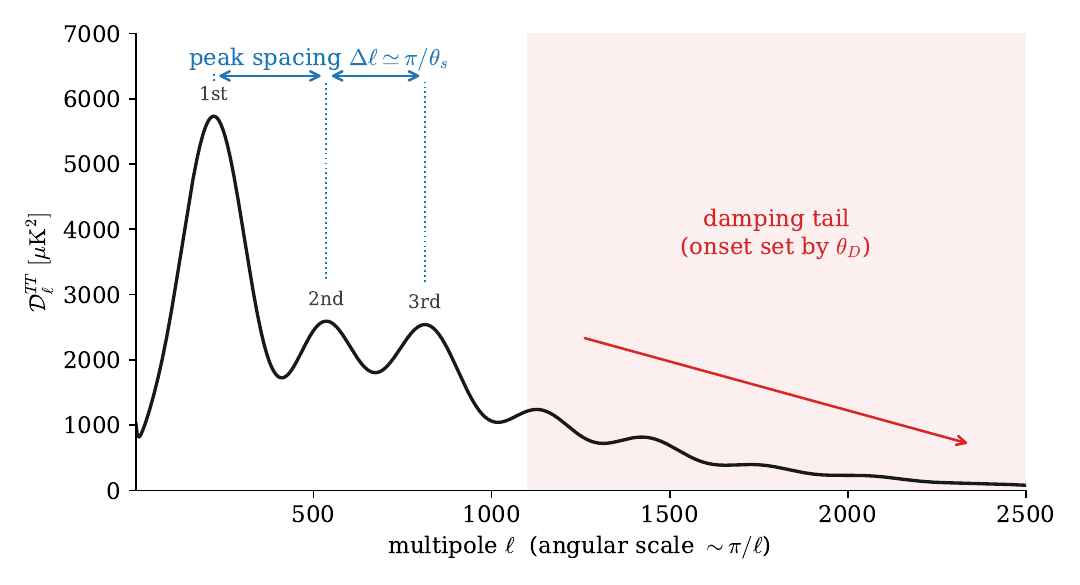}
\caption{Angular power spectrum of the CMB temperature anisotropies, computed for $\Lambda$CDM with the Planck 2018 best-fit parameters; the measured spectrum follows it closely. The multipole $\ell$ corresponds roughly to an angular scale $\pi/\ell$. The spacing of the acoustic peaks is set by the acoustic scale $\theta_s$, and the onset of the damping tail by the damping scale $\theta_D$. The density of gravitating matter is read from the ratio of the two scales (§\ref{subsec:inequality}); the relative heights of the second and third peaks are discussed in §\ref{subsec:peaks}.}
\label{fig:cmb}
\end{figure}

\subsection{Semantic production and further epistemic iterations}
\label{subsec:peaks}

Once the component is inferred, General Relativity and Boltzmann theory apply to it deductively, as they did for the redshift: like any stress-energy, it develops density perturbations under gravity, and these enter the physics of the acoustic peaks through the gravitational potential they source.

Consider the relative height of the second and third peaks (Fig.~\ref{fig:cmb}). Before recombination, the photon--baryon fluid oscillates in gravitational potential wells: gravity pulls it in, and the radiation pressure of the photons pushes it out. The inertia of the baryons shifts these oscillations towards the bottom of the wells, so that compressions, which give the odd peaks, come out stronger than rarefactions, which give the even ones---but only to the extent that the wells are still there at recombination. Baryons cannot sustain them, since they oscillate with the photons. Whether the new component can depends on its pressure. If it had pressure comparable to that of radiation, it would oscillate too, the wells would decay, and the third peak would fall well below the second. If its pressure is negligible, as the induction says, its overdensities persist and grow, the wells are sustained, and the alternation keeps the third peak comparable in height to the second \citep{Hu:2001bc}. The theory thus predicts
\begin{align}
\left[\begin{gathered}\text{non-baryonic, collisionless,}\\ \text{non-relativistic component}\end{gathered}\right]
\ \wedge\
\left[\begin{gathered}\text{perturbed Einstein}\\ \text{+ Boltzmann equations}\end{gathered}\right]
\quad&\implies\quad
\left[\begin{gathered}\text{3rd peak comparable}\\ \text{in height to the 2nd}\\ \text{(theory model)}\end{gathered}\right], \nonumber
\end{align}
which is exactly what the structured data model shows. The bidirectional scheme is used here from right to left, with new content: the component was not inferred from this feature of the data. The amount of gravitating matter is carried by the angular scales (§\ref{subsec:inequality}) and the heights of the first peaks, and its effect on the higher peaks saturates \citep[p.~302]{Baumann:2022mni}; what the third peak registers is not how much matter there is, but whether it sustains the wells. The deduced theory model could therefore have failed to match.

The identification completes a semantic production that runs from the angular scales of the spectrum to the heights of its peaks. Before it, the heights of the peaks are features of a curve; after it, they are the successive compressions and rarefactions of a fluid oscillating in potential wells, the outcome of a competition between gravity and radiation pressure. The odd--even alternation becomes a measure of how strongly the baryons load the fluid, and the height of the third peak a measure of whether something pressureless sustains the wells. The data acquire a physical content they did not have before, and so does the component. What was secured as a difference between two densities, and as non-baryonic, collisionless and non-relativistic, acquires a further content: it is what sustains the potential wells in which the photon--baryon fluid oscillates, without oscillating itself. Here the case differs from Newton's. The mass of Jupiter was a quantity of the theory before it was measured, and a pristine semantics could have supplied its meaning. Dark matter is a quantity of no theory of its own: on such a semantics it would remain the difference between two densities, a placeholder awaiting a theory. The content it has acquired comes from the identifications, and through them from General Relativity and Boltzmann theory, which deduce its theory models. The same component is also identified with other structured data that played no part in fixing its density, such as the growth of structure from the nearly smooth CMB to the galaxies we observe \citep[§§8.1--8.2]{Peebles:2022bya}.

The iterations continue. With its negligible pressure now a secured premise, a statistical identification of the full spectrum, together with CMB lensing and the matter power spectrum, fixes the density of the component to about one per cent. This is the parameter estimation of the textbook picture, but it presupposes the inferences reconstructed above: the parameter already has a place, and a meaning, in the program before it is given a precise value. On small scales, the same small velocity dispersion that makes the pressure negligible means that the component does not stream out of small overdensities; the theory model of a \textit{cold} component is identified with the small-scale matter power spectrum. Each such step refines what the program means by dark matter. Table~\ref{tab:examples} sets the three cases side by side: dark matter follows the pattern of Newton's argument, an abduction followed by a generalisation, with the difference that its generalisation must be warranted materially; the redshift requires no generalisation beyond what the Copernican principle supplies within the abduction.

\begin{table}[t]
\centering
\small
\renewcommand{\arraystretch}{1.25}
\begin{tabularx}{\linewidth}{>{\raggedright\arraybackslash}p{2.6cm}|>{\raggedright\arraybackslash}X>{\raggedright\arraybackslash}X>{\raggedright\arraybackslash}X}
\hline
 & \textbf{Universal gravitation} & \textbf{Cosmological redshift} & \textbf{Dark matter} \\
\hline
Structured data & Keplerian orbits & isotropic CMB map & CMB power spectrum \\
Framework & Laws of motion, Book~I, Rules of Reasoning & GR, Copernican principle & GR, Boltzmann theory, recombination physics and BBN \\
Newtonian abduction & inverse-square force towards each centre & FLRW geometry & theory model with $\Omega_m h^2 > \Omega_b h^2$ \\
Generalisation & one force, acting between all bodies, proportional to quantity of matter (Rules; materially, a fact of the domain) & --- & non-baryonic, collisionless, non-relativistic component (material induction, (F1)--(F4)) \\
Semantic production & satellite periods and distances $\to$ masses of Sun and planets & redshift $\to$ measure of cosmic expansion & peak heights $\to$ baryon loading and potential wells sustained \\
\hline
\end{tabularx}
\caption{The bidirectional scheme in the three cases.}
\label{tab:examples}
\end{table}

\section{Epistemic core}
\label{sec:core}

We now take the identification as the elementary unit of physical cosmology (§\ref{subsec:physical}), show how identifications are connected into an inferential net, along which semantic production runs (§\ref{subsec:net}), and define the epistemic core as what semantic production cannot do without (§\ref{subsec:core}). The core answers the question of which parts of $\Lambda$CDM have a clear physical status. Lines of research such as theories of the microphysical nature of dark matter (§\ref{subsec:core}) and baryogenesis (§\ref{subsec:baryogenesis}), although part of cosmological research, lie outside it.

\subsection{Identifications}
\label{subsec:physical}

The elementary unit of physical cosmology is the \textit{identification}: an instance of the bidirectional scheme in which, deductively given parts of the framework, a theory model is identified with a structured data model. The unit is more than a biconditional. On one side stands a structured data model, constructed from raw observations through models of the instruments and of the observer; on the other, a theory model deduced through parts of the framework; and the identification holds only given those parts.

Taken by itself, an identification has no direction. Read from left to right, it is a Newtonian abduction and secures its theory model; read from right to left with the same pair, it returns the data from which that model was secured. Which reading it receives, and whether it does more than either, depends on where its theory model comes from, and so on its relations to other identifications. The scale factor, secured from the isotropy of the CMB, meant no more than that isotropy allowed (§\ref{subsec:expansion}). It acquired further content only when a theory model deduced from FLRW geometry was identified with redshift data, in a second identification. Restructuring of data is therefore the work of connected identifications, and of no single one.

\subsection{The inferential net and semantic production}
\label{subsec:net}

Sections~\ref{sec:newtonian}--\ref{sec:darkmatter} have shown two kinds of connection between identifications. \textit{Through the theory}: once a theory model is secured, the framework deduces from it a new theory model, which is identified with new structured data; this is how FLRW geometry turns the redshift of spectral lines into a measure of cosmic expansion (§\ref{subsec:expansion}). \textit{Through material induction}: facts of the domain take a secured theory model to one that no theory of the framework supplies; this is how (F1)--(F4) take a theory model with $\Omega_m h^2 > \Omega_b h^2$ to a non-baryonic component (§\ref{subsec:induction}).\footnote{Identifications may be related in other ways, for instance by agreement, when different identifications fix the same quantity. Agreement transmits support only if the identifications target a single quantity, which must itself be secured \citep[§4]{Smeenk:Stein}. We leave it for future work (§\ref{sec:limits}).} We call the identifications of $\Lambda$CDM cosmology, together with the inferential connections among them, its \textit{inferential net}.

\textit{Semantic production} is a path through the net from one structured data model to another: a theory model secured by identification with the first is taken, through the theory or through material induction, to a theory model identified with the second, from which it was not inferred. Its minimal form has two identifications and one connection: data, theory, data. The second structured data model may be a new structuring of observations already in use, as with the satellites of Jupiter or the peaks of the CMB spectrum (§§\ref{sec:newtonian}, \ref{subsec:peaks}). Along such a path, the data at its end are restructured, and the theoretical structure through which it passes acquires content beyond the data that secured it. Physical cosmology, in this sense, is the practice of the bidirectional scheme across the net.

A fit relates numbers to numbers: a parametrised function is adjusted to the data, and the resulting values carry no more content than the function fitted. Semantic production does something else: through it the data are reread in the vocabulary of the theory. Hubble's diagram shows the difference. As a linear relation between redshifts and distances, $cz = H_0 d$, it yields a coefficient, and Hubble himself regarded the reading of $cz$ as a velocity as a theory still to be tested; nor did the relation say relative to what, or measured how, such a velocity would be. Identified with the theory model of eq.~\eqref{eq:redshift}, where $u^a_e$ and $u^a_o$ are the four-velocities of comoving fundamental observers, the relation is the first-order expansion of that model for nearby sources. The coefficient becomes the present expansion rate, $H_0=\dot a/a$ today, and the velocity acquires a definite content: the rate at which the proper distance between comoving observers grows. The theory model reaches Hubble's data from FLRW geometry, secured from the isotropy of the CMB and not from redshifts; read from right to left with a pair secured from the redshifts themselves, the scheme would add nothing.

The connections chain. In the case of dark matter, the ratio of the acoustic and damping scales secures, by Newtonian abduction, a theory model with more gravitating than baryonic matter; material induction takes it to a non-baryonic, collisionless, non-relativistic component; General Relativity and Boltzmann theory deduce the perturbations of that component, whose theory models are identified with the height of the third peak, the growth of structure and, once its velocity dispersion is taken into account, the small-scale matter power spectrum (§\ref{subsec:peaks}). Each of these is the end of a semantic production that begins in the angular scales of the spectrum. An identification \textit{depends} on an element of the program when it uses that element, or when its theory model is reached from that element through the net; a semantic production depends on whatever its identifications and connections depend on. The semantic production that ends in the third peak depends on the negligible pressure of the component, on the facts (F1)--(F4) that secured it, on the parts of General Relativity and Boltzmann theory that deduce its perturbations, and on the construction of the power spectrum from which both the angular scales and the heights of the peaks are read.

The two kinds of connection are interrelated: the facts that license the material induction are pieces of the theories of the framework: that all stress-energy gravitates (F1) belongs to General Relativity, that photons scatter only off charged matter (F2) to the low-energy limit of the interaction of light and matter, and that a non-relativistic species coupled to no relativistic one has negligible pressure (F3) to kinetic theory. The same pieces, applied to the component they helped to secure, deduce its perturbations. What an induction warranted by the facts of a theory secures, that theory can then develop, and this is why material induction, without being required for semantic production, favours it.

\subsection{The epistemic core}
\label{subsec:core}

\citet{Smeenk:Stein} concludes that the central question facing $\Lambda$CDM ``is not whether calculated features of large scale structure, expansion history, and other cosmological observables can be fit with a particular choice of parameters. Rather the question is whether the model has a clear physical status''. On our account, a clear physical status belongs to what semantic production cannot do without.

\begin{definition*}
The \emph{epistemic core} of $\Lambda$CDM cosmology consists of the elements on which the semantic production of its inferential net depends, and which cannot be replaced without loss of that semantic production. An element is \emph{replaced without loss} when something that does not entail it, given the framework, secures the same semantic production.
\end{definition*}

Dependence alone does not suffice. A particle theory of dark matter, a WIMP say, does deduce the fluid of §\ref{sec:darkmatter}: through kinetic theory, a population of particles yields, on coarse graining, a fluid with a density, negligible pressure and a free-streaming length. The identification with the third peak can therefore be reached from the WIMP, and in this sense depends on it. But it can equally be reached from an axion, or from the fluid alone. What the semantic production requires is only what all of these share, and this is what the condition of replacement without loss isolates. The replacement must secure the same identifications, reached through the net, by which structured data are restructured, and it must not entail what it replaces. Both clauses are needed. Securing the same semantic production is not enough, since the WIMP secures everything the fluid secures, but only because, given the framework, it entails the fluid; were that enough, the fluid would be replaced by each of its candidates, and indeed any element by its conjunction with anything else. The axion, by contrast, secures what the WIMP secures without entailing it, and so replaces it without loss.

Since each identification holds given the parts of the framework it uses, and identifies a theory model with a structured data model that had to be constructed (§\ref{subsec:physical}), the elements under test are of three kinds: the structured data models and what their construction requires, including the schematised observer; the parts of the theories, background theories and constitutive principles through which theory models are deduced, induced and identified; and the theory models these secure, among them the components of §\ref{sec:components}. The core is epistemic rather than ontological, and contains elements of all three kinds. The test is applied within the framework and at the present precision of the data. It does not ask how an element enters the program. Dark matter enters by Newtonian abduction and material induction, but a posit could also belong to the core, if it came to support semantic production that nothing else secures. A replacement must secure the same semantic production, not merely as much. Where two elements secure the same semantic production and neither entails the other, neither belongs to the core, and what belongs to it is what they share, as in the weaker form of Newtonian abduction (§\ref{sec:newtonian}). At the other extreme, a parameter introduced only to improve a fit is identified with the data from which its value was obtained, and with nothing else; no semantic production depends on it, and it is replaced without loss by nothing at all. A mechanism of baryogenesis, as §\ref{subsec:baryogenesis} shows, is in the same position.

The first application is to dark matter itself. \citet{DeBaerdemaeker2025} distinguishes astrophysical dark matter, fixed by its gravitational role, from fundamental dark matter, its microscopic identity as a WIMP, an axion or a primordial black hole. The identifications of §\ref{subsec:peaks} depend on the fluid, characterised by its density, negligible pressure and velocity dispersion. Every candidate that secures them entails the fluid, since it secures them only through the fluid it yields; and nothing that lacks the fluid secures them, since a component with pressure would let the potential wells decay, and a hot one would stream out of small overdensities. The fluid therefore belongs to the core. A WIMP does not: the fluid, which entails no candidate, secures the same identifications, and so does an axion. The net does not care what the fluid is made of, as long as it behaves as a non-relativistic species (F3). Astrophysical dark matter belongs to the core; fundamental dark matter does not.

The verdict agrees with how each enters the program. Since many candidates yield the same fluid, no structured data model of the program is equivalent to a particle model, and there is no Newtonian abduction to the particle level. Unlike the induction to the component (§\ref{subsec:induction}), securing a candidate would require changing the framework, by adding a theory beyond the Standard Model, rather than incorporating a phenomenological model through the latitude the framework leaves (§\ref{sec:components}). What the core provides a candidate is a set of necessary conditions: it must yield a gravitating, collisionless, cold fluid of the measured density. A hot candidate fails the identification with the small-scale matter power spectrum and is excluded. Nor can exclusions add up to an identification: the induction of §\ref{subsec:induction} was in part eliminative, but licensed by a fact, (F3), that divides species exhaustively, whereas no fact of the domain makes a list of particle candidates exhaustive. Among candidates that meet the conditions the core cannot choose; they acquire their meaning, if at all, in another framework with its own schematised observers, such as that of a direct-detection experiment.

De Baerdemaeker's distinction is thus grounded: astrophysical dark matter is what cannot be replaced; fundamental dark matter is what it replaces. De Baerdemaeker draws the distinction within the debate about realism concerning dark matter, in which what the program means by dark matter plays a central role. Having grounded the semantics of the program in its epistemology rather than in its ontology \citep{curiel2020}, we take no side in that debate.\footnote{\cite{Martens2022} argues that we cannot yet be realists about dark matter because the concept common to all its candidates is too thin: ``stuff'' that gravitates as if it contributed about a quarter of the cosmic energy budget. \cite{Vaynberg2024} defends realism on the strength of lensing detections such as the Bullet Cluster, and \cite{DeBaerdemaeker2025} on the strength of the distinction between astrophysical and fundamental dark matter; \cite{Allzen2026} replies that a description all candidates share cannot pick out one of them \citep[see also][]{Allzen2021,Hacking1989}. Our account bears on the debate only through the meaning it assigns. To whatever causes the gravitational effects attributed to dark matter, the identifications of §\ref{sec:darkmatter} add that it is collisionless, cold, and what sustains the potential wells in which the photon--baryon fluid oscillates, properties shared by every candidate that meets the conditions of the core. Whether that meaning suffices for the realist's commitment we leave open.} This also answers Smeenk's mortgage. On his picture, the consistent cosmological measurements of the dark sector are only a ``down payment'', and repayment requires ``a compelling physical account of the dark sector, susceptible to non-cosmological tests''. For dark matter, the picture runs together two things. Astrophysical dark matter is not a free parameter but inferred, and it is paid for within the net. What remains outstanding is fundamental dark matter, which belongs to another framework. The repayment is real, but it is not owed by the core.

The criterion applies to the theories as well: they enter the core only in the part the identifications require. The net needs Thomson scattering; quantum electrodynamics yields it, but its low-energy limit, which classical electrodynamics shares, replaces it without loss, so the loop corrections to the magnetic moment of the electron lie outside the core. Likewise, FLRW geometry, its linear perturbations and weak lensing belong to it, but not strong-field General Relativity, which is warranted by other observations and enters no identification through which cosmological data are reread. The restriction is epistemic: General Relativity as a whole stands behind the part of it in the core. Constitutive principles enter whole. The same holds on the side of the data: the models of the instruments, their calibration and the subtraction of foregrounds enter the core only in the part the identifications require, and two procedures of foreground subtraction that yield the same map replace each other without loss, leaving in the core what they share. Since the definition is relative to precision, so is the core: at present precision, recombination already requires the two-photon decay of hydrogen and the escape of Lyman-$\alpha$ photons \citep[§2.3]{Weinberg:2008}, and corrections that can be replaced today may not be tomorrow. The core grows with precision, as an adequate semantics must allow \citep[fn.~22]{Curiel_2020}.

By this definition, the baryon density, the dark matter fluid---its density, negligible pressure and coldness---and the optical depth $\tau$ belong to the core, together with the Copernican principle and the required parts of General Relativity, Boltzmann theory, atomic physics and the construction of the data; FLRW geometry is what these jointly secure. Whether dark energy and the primordial power spectrum belong to it are questions we address elsewhere. This is our answer to Smeenk's question: these are the elements of $\Lambda$CDM that have a clear physical status, since the data are reread through them and through nothing that could take their place. Rigidity follows: an element of the core cannot be removed without undoing the identifications that depend on it, and with them those downstream in the net. Replacement is understood within the framework; a rival framework does not replace an element of this net but builds another, whose core would have to be determined in turn.
\subsection{Beyond the core: baryogenesis}
\label{subsec:baryogenesis}

The baryon density belongs to the core, but its value raises a question. Background particle physics and the thermal history of the early universe predict that, from a state with equal numbers of baryons and antibaryons, almost all of them annihilate, leaving a baryon density many orders of magnitude below the one observed \citep[§3.2.3]{Baumann:2022mni}. Unless the asymmetry is set as an initial condition, as inflation is usually taken to exclude, $\Omega_b h^2 \neq 0$ calls for a mechanism that generated it: baryogenesis.

The inference begins as for dark matter. That $\Omega_b h^2 \neq 0$ is itself a structured data model, from which a Newtonian abduction proceeds. From a symmetric state, an excess of baryons can be produced only if baryon number is violated, C and CP are violated, and the universe departs from thermal equilibrium \citep{Sakharov:1967dj,Weinberg:2008}; where these conditions hold, some asymmetry is generically produced. In the weaker form of Newtonian abduction,\footnote{The step from the conditions to a particular class of mechanisms may require further inferences, some of them inductive. \citet[§3.3]{Weinberg:2008} also notes an exception to the third condition, since the expansion violates time-reversal symmetry; the family secured is then wider, and what its members share is the violation of baryon number and of C and CP.}
\begin{align}
\left[\begin{gathered}\text{quantum field theory,}\\ \text{thermodynamics;}\\ \text{no initial asymmetry}\end{gathered}\right]
\implies
\left[\ \left[\begin{gathered}\Omega_b h^2 \neq 0\\ \text{(structured data model)}\end{gathered}\right]
\iff
\left[\begin{gathered}\text{theory models satisfying}\\ \text{Sakharov's conditions}\end{gathered}\right]\ \right]. \nonumber
\end{align}
What is secured is the conditions, not a mechanism, and many mechanisms satisfy them. Suppose one is chosen, with its parameters set to yield the observed value. Its theory model is then identified with $\Omega_b h^2$, but with nothing else: no theory model deduced from it is identified with structured data from which it was not inferred, and so it produces no meaning beyond the value it was chosen to reproduce. $\Omega_b h^2$, which entails no mechanism, replaces it without loss, and baryogenesis lies outside the core.

The contrast with dark matter does not lie in the amount of evidence: in our reconstruction both confront the same structured data model, the angular power spectrum of the CMB. It lies in how their theory models reach it. The dark matter component, once secured, yields a theory model identified with a feature of the spectrum from which it was not inferred, the height of the third peak; a mechanism of baryogenesis yields only the value it was tuned to. For the same reason, a mechanism receives no support from the spectrum: on a hypothetico-deductive reading, conjoined with $\Lambda$CDM it entails the spectrum and inherits its confirmation, an instance of the tacking problem \citep{Glymour:1980}\footnote{If confirmation consists in entailing the evidence, then whenever a hypothesis $H$ entails evidence $E$, so does the conjunction of $H$ with any further hypothesis $X$, and $X$ is confirmed by $E$ although it does no work in deriving it. This is the hypothetico-deductive picture's first shortcoming, stated in §\ref{sec:intro}.}, whereas on ours the conjunction is the right-to-left reading of the scheme with nothing new on the right. The verdict is not final. Some mechanisms leave further imprints, such as baryon isocurvature perturbations, and leptogenesis ties the asymmetry to neutrino masses; a mechanism identified with such a feature could no longer be replaced without loss, and would enter the core.
\section{Conclusions and outlook}
\label{sec:limits}

We have argued that the epistemic core of $\Lambda$CDM cosmology answers the question \citet{Smeenk:Stein} leaves open: which parts of the model have a clear physical status. They are the elements on which semantic production depends, and which cannot be replaced without losing it: without losing the paths through the net, from data through theory to new data, along which the data are restructured. The core thereby discriminates between the knowledge $\Lambda$CDM cosmology provides---FLRW geometry, the baryon density, the dark matter fluid, the parts of General Relativity, kinetic theory and atomic physics, and of the construction of the data, that the identifications require---and what lies beyond it: parameters introduced only to fit, on which no semantic production depends, on one side, and baryogenesis or the microphysics of dark matter on the other.

Second, phenomenological models can give meaning. Dark matter is not a placeholder for a gap in the fit. Inferred from the CMB, it acquires content through the identifications of its theory models with data from which it was not inferred: it is what sustains the potential wells in which the photon--baryon fluid oscillates, and what lets structure grow. What the program means by dark matter---gravitating, collisionless, cold matter---is fixed in this way, within the framework and at the precision of its data; what remains outstanding on Smeenk's mortgage is only its microphysical identity.

Third, the methodology that achieves this is Newton's: Newtonian abduction, which secures theory models deductively given the framework \citep{Curiel_2020}, and material induction, licensed by facts of the domain \citep{Norton2024}, combined as in the \textit{Principia}. Each identification is deductive given the framework; the inferential connections among them, deductive or materially inductive, make new identifications possible, and it is this combination that produces meaning.

Nor is core membership settled by explanation. Phenomenological components are often appraised by their explanatory power, their capacity to account for what the rest of the model leaves as unexplained fine-tunings \citep{Earman:1999zia}. Explanatory power and the core come apart in both directions. The optical depth $\tau$ belongs to the core, yet its value awaits a theory of reionization. Conversely, a mechanism of baryogenesis would explain a quantity of the core, and a WIMP, which as a thermal relic yields roughly the right abundance \citep[§3.2.2]{Baumann:2022mni}, would explain the value of $\Omega_c h^2$; yet $\Omega_b h^2$ and the dark matter fluid replace them without loss. Explanatory power measures how well an explanans accounts for its explanandum; it is silent on whether the explanans can be replaced without losing semantic production.

Finally, the core generates new questions. The first concerns multiple lines of evidence and measurement. On our account, evidence for a component is the successful identification of a theory model, deduced from premises already secured, with structured data that played no part in securing them, and that it could have failed to reproduce, as with the third peak. Dark matter receives evidence of this kind from several lines, and its density is measured in several ways. \citet[pp.~510--511]{Smeenk:2019} reads the agreement of such determinations---among them more than a dozen ways of measuring the matter density---as an overdetermination argument like Perrin's for atoms, whose strength depends on whether the agreement would be expected even if the theories used to obtain it were false. On our account, agreement is a further kind of connection between identifications (§\ref{subsec:net}), and it presupposes that the different identifications target a single quantity. Whether they do, and how their agreement bears on the core, is not settled by the definition; it is here that the persistent tensions among measurements of cosmological parameters become relevant. The second concerns inflation. The abduction to Sakharov's conditions presupposes that the baryon asymmetry is not an initial condition, and the primordial power spectrum enters the program as initial data; whether inflation, which is meant to supply both, could be replaced without loss by the initial conditions it supplies, as baryogenesis is by $\Omega_b h^2$, we address in separate work. The third concerns dark energy. Recent results have revived interest in evolving dark energy \citep{DESI:2025zgx}, and parametrised models of it enter the framework as phenomenological models. Whether they are semantically productive, like dark matter, or can be replaced without loss by a parameter of a fit, is the question the epistemic core poses to them. A last question concerns alternatives to the framework. A rival framework, such as one that modifies General Relativity, does not replace an element of this net but builds another, whose identifications and core would have to be determined in turn (§\ref{subsec:core}). Comparing epistemic cores across frameworks, rather than appraising rival theories by criteria such as ad-hocness \citep{DuerrWolf:2023}, is a project for future work.

\begin{bmhead}[Acknowledgments.]
We would like to thank the Utrecht Philosophy of Astronomy \& Cosmology (UPAC) research group, in particular Niels Martens, and the SPACE reading group, in particular Jamee Elder, Tianzhe Cozette Shen and Rami Jhreige, for their useful feedback. We would also like to thank Anastasiia Lazutkina for introducing us to Curiel's work on Newtonian abduction, which shaped the methodology of this paper.

This project has received funding from the European Union's Horizon Europe ERC programme (ERC Starting Grant Agreement No 101076402 -- COSMO-MASTER). Views and opinions expressed are however those of the author(s) only and do not necessarily reflect those of the European Union or the European Research Council Executive Agency (granting authority). Neither the European Union nor the granting authority can be held responsible for them.
\end{bmhead}

\bibliographystyle{psalike}
\bibliography{citations}

\end{document}